\documentclass{article}
\usepackage{soul}           
\usepackage{booktabs}
\usepackage{tabularx}
\usepackage{float}
\usepackage{PRIMEarxiv}
\usepackage[utf8]{inputenc} 
\usepackage[T1]{fontenc}    
\usepackage{hyperref}       
\usepackage[all]{hypcap}   
\usepackage{url}            
\usepackage{booktabs}       
\usepackage{amsfonts}       
\usepackage{amssymb}        
\usepackage{nicefrac}       
\usepackage{microtype}      
\usepackage{lipsum}
\usepackage{svg}
\usepackage{fancyhdr}       
\usepackage{graphicx}       
\usepackage{natbib}
\usepackage{tcolorbox}      
\usepackage{xcolor}         
\usepackage[skip=2pt]{caption}        
\usepackage{enumitem}       
\usepackage{titlesec}       
\usepackage{pdflscape}

\usepackage{listings}
\usepackage{adjustbox}
\usepackage{multirow}
\usepackage{tikz}
\usetikzlibrary{positioning, fit, backgrounds, calc, decorations.pathreplacing}

\graphicspath{{media/}}     

\definecolor{customgrey}{gray}{0.6}
\newcommand{\inlinecode}[1]{{\setlength{\fboxsep}{1.5pt}\colorbox{gray!15}{\texttt{#1}}}}
\newtcolorbox{editorial}{
    colback=white,
    coltext=customgrey,
    boxrule=0pt,
    leftrule=2pt,
    colframe=customgrey,
    left=8pt,
    right=0pt,
    top=2pt,
    bottom=2pt,
    fontupper=\itshape,
    sharp corners
}

\titlespacing{\section}{0pt}{15pt}{8pt}

\title{Task-Bound, Claim-Rich Authentication for Agent-to-Agent Communication

}

\author{
\textbf{  
Debora Comparin${}^{1,2}$\thanks{\mdseries Corresponding author: \texttt{debora.comparin@thalesgroup.com}},
Yonatan Arguello ${}^{1}$,
Paul Sydney Orozco ${}^{1}$
} \\ 
\textbf{
Ward Duchamps ${}^{1}$, 
Viswanath S Chirravuri${}^{1}$, 
Mike Smith${}^{3}$,
Antoine Larmanjat${}^{3}$
}
\\[1ex]
${}^{1}$Thales 
\quad ${}^{2}$UC Berkeley 
\quad ${}^{3}$Google
}

\begin{document}
\maketitle

\begin{abstract}
Autonomous AI agents increasingly act as independent principals, invoking tools and delegating tasks to other agents without a human confirming each step. Before an agent acts on another's request, it must establish who is calling, a problem of authentication. In the A2A protocol, an Agent Server may need to demand further proof of identity in the middle of a long-running task, possibly while the Agent Client is offline, and may need rich, context-dependent claims about its caller. We capture these needs as three requirements: step-up authentication, asynchronous long-running tasks, and a rich set of identity and context claims. We assess the OAuth 2.0 Client Credentials grant that A2A supports today, with its registration variants, and the emerging alternatives HTTP Message Signatures, x401 and AAuth, and find that none meets all three. We propose an in-protocol, task-bound, claim-rich Agent Client authentication mechanism for A2A in which the Agent Server issues an identity challenge and the Agent Client answers with a holder-bound Verifiable Presentation, both carried inside the A2A messages and bound to the task, with no runtime dependency on a third-party authorization server. The mechanism meets all three requirements. A security analysis, with six properties verified in ProVerif for an unbounded number of sessions, shows that the authentication exchange remains secure against an attacker that fully controls the agent's reasoning model (its LLM): the proof is produced only by a deterministic signing component whose private key the LLM never holds, and the Agent Server processes the task only after the authentication exchange has completed, which keeps that exchange separate from the task content. The analysis also identifies one weakness, a takeover of the task session when a presentation leaks before use, and shows that binding the presentation to the TLS channel removes it. A reference implementation and its test suite demonstrate the mechanism over A2A.
\end{abstract}


\section{Introduction}
\label{sec:motivation}

Autonomous AI agents increasingly act as independent principals. They interpret a goal, plan their own steps, and invoke tools and other agents to carry it out, often without a human confirming each step. The Agent2Agent (A2A) protocol~\citep{a2aprotocol,a2aspec} lets such agents discover and call one another. When an agent (Agent Server) receives a request from another agent (Agent Client), it must first establish who is calling; authorization decisions presuppose this authentication.

Agent-to-agent interaction differs from the calls between pre-registered pieces of software for which most authentication mechanisms were designed. An agent client selects its counterparties at runtime, so it may call an Agent Server it has never interacted with before. The work it requests is a task that may run for a long time, stream partial results, or pause and resume after the caller has gone offline. And because an agent plans its own steps, the Agent Server cannot know in advance everything it will need to know about its caller: midway through a task it may need a stronger proof, or an additional attribute such as the responsible owner, the model in use, or the execution environment. Section~\ref{sec:usecase} describes this use case, and Section~\ref{sec:requirements} derives three requirements from it: step-up authentication during a task (R1), identity requirements that persist as the state of an asynchronous, long-running task (R2), and a rich set of identity and context claims that can feed the authorization policy (R3).

A2A today relies on the client authentication mechanisms that OpenAPI security schemes~\citep{openapi} can describe, chiefly the OAuth 2.0 Client Credentials grant. Other mechanisms exist: HTTP Message Signatures, a published IETF standard that does not itself define agent identity, and x401 and AAuth, which are still drafts. We compare all of them with the three requirements (Sections~\ref{sec:a2a-authn-today}--\ref{sec:requirements-assessment}). None meets all three. 

We therefore propose an extension of the A2A protocol where the Agent Server authenticates the Agent Client as part of the A2A message payload, bound to the task (Section~\ref{sec:proposal}). Moving the authentication into the message payload raises a security question that we answer in Section~\ref{sec:conditions}: it must not allow the agent client's reasoning component, which can be manipulated by prompt injection, to fabricate its own proof, and it must ensure the Agent Server processes the task only after the authentication exchange has completed, and that
exchange stays separate from the task content.

\subsection{Contributions} This paper makes the following contributions:
\begin{itemize}
  \item We describe a use case for Agent Client authentication in A2A and derive three requirements from it (Sections~\ref{sec:usecase} and~\ref{sec:requirements}).
  \item We assess the client authentication mechanisms available for A2A against these requirements: the OAuth 2.0 Client Credentials grant with its registration variants, and the alternatives HTTP Message Signatures, x401 and AAuth. None meets all three (Sections~\ref{sec:a2a-authn-today}--\ref{sec:requirements-assessment}).
  \item We propose an extension of the A2A protocol in which an Agent Server challenges and verifies an Agent-Client-bound Verifiable Presentation carried within A2A messages, without a runtime dependency on a third-party Authorization Server, and which meets all three requirements (Section~\ref{sec:proposal}).
  \item We analyze the security of the proposal against an attacker that fully controls the agent's reasoning component. We define attacker classes and security properties, verify the properties with ProVerif for an unbounded number of sessions, show by mutation that each verification step is necessary, and identify one weakness under presentation leakage together with its fix. We also provide a reference implementation with an evaluation of its correctness (Sections~\ref{subsec:refimpl}, \ref{subsec:refTests} and~\ref{sec:conditions}).
\end{itemize}

\subsection{Structure of the paper} The remainder of this paper is organized as follows. Section~\ref{sec:definitions} establishes the terminology and Section~\ref{sec:usecase} the use case, from which Section~\ref{sec:requirements} derives the requirements. Section~\ref{sec:a2a-authn-today} examines how A2A authenticates agent clients today, and Section~\ref{sec:alternatives} describes alternative Agent Client authentication mechanisms. Section~\ref{sec:requirements-assessment} compares all of them with the requirements. Section~\ref{sec:proposal} presents the proposed extension to the A2A protocol, and Section~\ref{sec:conditions} analyzes its security. Section~\ref{sec:relatedwork} discusses related work. Sections~\ref{sec:studylimitations} and~\ref{sec:future} discuss the limitations of this study and directions for future work, and Section~\ref{sec:conclusions} concludes.

\section{Definitions}
\label{sec:definitions}

The following section introduces the definitions that are relevant for this paper. 

An \textbf{Agentic AI} or \textbf{AI Agent or Agent} is an autonomous software entity that interprets goals, formulates intent, and executes actions, often by invoking external tools, APIs, or other agents, to achieve outcomes on behalf of users. Its behavior is driven by model-based reasoning, typically relying on Large Language Models (LLMs) or other Foundation Models (FMs) to analyze context, generate plans, and adapt its actions dynamically~\citep{itu-xdpidm-aai}.

Crucially, because of this model-based reasoning, AI agents are inherently non-deterministic. Unlike traditional static software clients, they autonomously select execution paths and invoke tools that may not be fully anticipated by the user at the time of the request. Furthermore, these entities increasingly operate within Multi-Agent Systems (MAS), where an initial agent may autonomously spawn or delegate sub-tasks to a swarm of downstream agents, acting as a composite and highly dynamic execution chain.

A \textbf{Principal} is the party on whose behalf an agent acts: it delegates a task to the agent and receives its outcome. A Principal is either a human user or another agent; in a multi-hop MAS, the Principal of a downstream agent is typically the upstream agent that delegated the sub-task to it. The Principal is distinct from the \textbf{Subject} who is the Legal or Natural Person accountable for an agent, although in simple deployments the two may coincide.

A \textbf{Task} is the unit of work that an Agent Client asks an Agent Server to carry out on behalf of its Principal. A Task is stateful, has a stable identifier (in A2A, the \texttt{task\_id}) and a lifecycle that the Agent Server tracks as task state, for example submitted, working, authentication required, and completed or failed~\citep{a2aspec}. A task may be long-running: the Agent Server may work asynchronously, stream partial results, or pause and resume after the Agent Client has gone offline. The task, rather than any single connection or request, is therefore the unit to which the Agent Server's identity requirements and the Agent Client's proofs are bound.

A \textbf{Context} is anchored by a \texttt{context\_id}, which logically groups multiple related tasks (\texttt{task\_id}) and message objects to provide continuity across a series of interactions~\citep{a2aspec}. This creates a hierarchical layer: one context may comprise several tasks, each task can span multiple request-response exchanges that need not occur in a single connection or session.

Within a single interaction, agents take on two complementary roles. 

An \textbf{Agent Client} is the agent that initiates an interaction by sending a request to another agent to have a task carried out on its behalf. In the identity handshake defined by this paper, the Agent Client acts as the \textbf{Holder Agent}: it holds an identity credential, and when challenged it constructs and presents a verifiable proof of that identity before its request is fulfilled.

An \textbf{Agent Server} is the agent that receives and fulfills requests from an Agent Client. In the identity handshake, the Agent Server acts as the \textbf{Verifier Agent}: it declares its identity requirements, issues an identity challenge to the Agent Client, and validates the returned proof before performing any task. 

A single agent may act as a client in one interaction and as a server in another; in a multi-hop MAS, an intermediate agent is typically the server for an upstream caller and the client toward a downstream agent.

\section{Use case: agent client authentication}
\label{sec:usecase}

The use case addressed in this paper can be summarized in one question: \emph{how does an Agent Client prove its own identity to an Agent Server?}

The authentication itself involves only two parties. The Agent Client presents a credential i.e. proof about itself, and the Agent Server verifies it to establish which agent it is talking to and optionally which Subject is responsible for that agent. In other words, the Agent Client authenticates in its own name (a two-party pattern, e.g.\ the OAuth 2.0 client credentials grant, often called ``two-legged'' OAuth).

This exchange takes place within a wider interaction that starts with a third party, the \textbf{Principal}. A Principal, either a human user or another agent, gives a task to an \textbf{Agent Client}. To carry out the task, the Agent Client decides at runtime to rely on an \textbf{Agent Server} that it may never have interacted with before, and the Agent Server must authenticate the Agent Client before doing any work. This is a common and general pattern for autonomous agents, not a niche scenario, which is why we take it as the use case for this paper.

\paragraph{Phase 1: initial authentication}
\begin{enumerate}
    \item The Principal gives a task to the Agent Client. Neither the Principal nor the Agent Client knows in advance which Agent Servers the Agent Client will contact to complete it.
    \item The Agent Client discovers and selects a suitable Agent Server, possibly through an Agent Registry, and asks it to perform (part of) the task.
    \item The Agent Server requests the Agent Client to authenticate following the mechanisms it supports.
    \item The Agent Client follows one of the supported mechanisms and presents a proof of its identity to the Agent Server.
    \item The Agent Server verifies the proof. If verification fails, the task is not performed.
\end{enumerate}

The Agent Server then begins work. The task is typically \emph{long-running}: the Agent Server may work asynchronously, stream partial results, or pause and resume after the Agent Client has gone offline. The point at which a further authentication is required need not coincide with the opening request.

\paragraph{Phase 2: step-up authentication (mid-task)}
\begin{enumerate}\setcounter{enumi}{5}
    \item As the task progresses, the Agent Server reaches a step that demands more than the initial proof,  for example, a higher-assurance identity proof, or disclosure of an additional identity attribute that was not required at the opening exchange. It issues a further challenge that was not foreseen at step~3. The requirement is about identity, \emph{who} the Agent Client is; deciding \emph{what} it may then do remains authorization, which is out of scope.
    \item The Agent Client presents the additional proof.
    \item The Agent Server verifies it. If verification fails, the task does not proceed.
    \item Once the step-up is satisfied, the Agent Server completes the task and returns the result.
    \item The Agent Client returns the result to its Principal.
\end{enumerate}

\begin{figure}[!htbp]
\centering
\includegraphics[width=\linewidth]{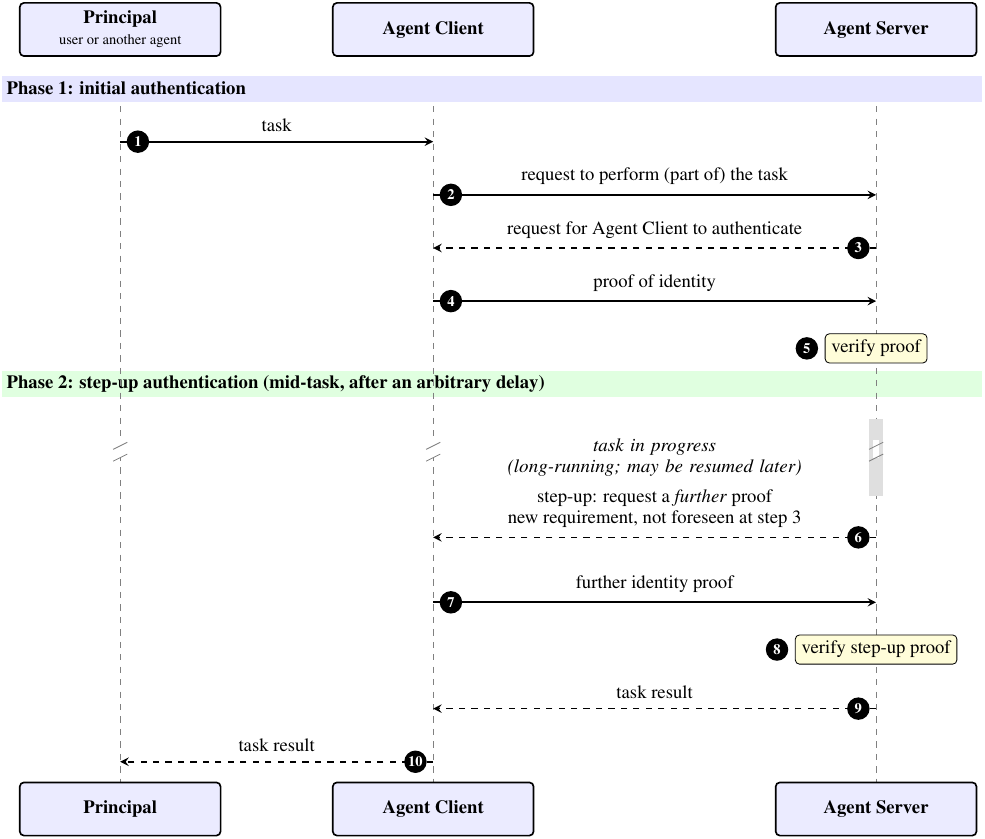}
\caption{Use case over the task lifecycle. \emph{Phase 1} authenticates the Agent Client once, before work begins (steps 1--5). The task is then long-running (the Agent Server works asynchronously and may be resumed after a delay). \emph{Phase 2} shows \emph{step-up}: mid-task, the Agent Server issues a \emph{further} authentication requirement that was not foreseen at step~3, which the Agent Client must satisfy before the task completes (steps 6--10). Neither the asynchronous gap nor the mid-task step-up is served by a single authentication at the opening request.}
\label{fig:usecase}
\end{figure}

Four related aspects of this use case are outside the scope of this paper:
\begin{itemize}
    \item \textbf{Delegation of authority by the Principal to the Agent Client.} We do not address whether, or how, the Principal has authorized the Agent Client to act on its behalf towards the Agent Server. For example, a user may allow an agent to access the user's own data or account held by the Agent Server, and the Agent Server may then want to check that this permission was actually granted. This scenario involves three parties, because the Agent Server relies on the Principal's consent (e.g.\ the OAuth 2.0 authorization code grant, often referred to as ``three-legged'' OAuth). In our use case, we simply assume that the Agent Client received its task legitimately (step 1). Such delegation can be built on top of the authentication described here, but it is a separate problem.
    \item \textbf{Authorization by the Agent Server to the Agent Client.} Once the Agent Client is authenticated, the authorization decision, that is, whether the Agent Server actually performs the task and the policy that governs that decision, is out of scope. We provide the verified identity on which such a decision can be based, but we do not define the policy, the permissions, or the enforcement that consume it.
    \item \textbf{Multi-hop delegation.} We consider a single Agent Client authenticating to a single Agent Server. We do not address chains in which an Agent Server acts, in turn, as an Agent Client towards a further agent, and identity or authority must be carried and re-verified across the chain. We regard the two-party authentication defined here as the building block on which such multi-hop extensions can be built (Section~\ref{sec:future}).
    \item \textbf{The Agent Client's disclosure policy.} The Agent Server states which identity claims it requires, and the Agent Client can disclose only those claims while withholding the rest of its credential (selective disclosure). Whether the Agent Client should agree to disclose a requested claim, and on what grounds it may refuse, is a decision for the Agent Client and the Subject responsible for it, governed by their own privacy and data-minimization policy. We do not define that policy; if the Agent Client declines to disclose a required claim, the Agent Server does not perform the task.
\end{itemize}

\section{Requirements}
\label{sec:requirements}

The use case imposes three requirements on any authentication mechanism intended to serve it.

\begin{description}
    \item[\textbf{R1: Step-up authentication.}] The Agent Server must be able to raise its identity requirement during a task, not only at the opening request. Because an agent interprets a goal and plans its own steps, the full set of identity claims the Agent Server will need cannot be fixed in advance; a task may proceed under an initial proof and later reach a point that demands a stronger or additional one.
    \item[\textbf{R2: Auth requirement stays with the task, and the proof binds to the task.}] A task may run for an extended period, stream partial results, or pause and resume after the Agent Client has gone offline. The authentication requirement must consequently be held as part of the task's state: recorded when it arises, delivered to the Agent Client when it next reconnects or is notified, and satisfied by a proof bound to that specific task.
    \item[\textbf{R3: A rich set of identity and context claims.}] The Agent Server decides whether to proceed with a task on the basis of what it can establish about the caller (Section~\ref{sec:usecase}). The exchange must therefore be able to convey verifiable claims about the Agent Client rather than only an assertion that some pre-registered software is calling. A single coarse identifier is insufficient. Two sub-requirements follow.
    \begin{description}
        \item[\textbf{R3a: Dynamic, context-dependent attributes.}] Beyond a stable identifier, the relevant claims include attributes that describe the agent and its execution context at runtime, for example the Agent Client Subject, the model in use, the trusted execution environment (TEE) it runs in, a software or AI bill of materials (SBOM / AIBOM), and any accreditation it holds. 
        \item[\textbf{R3b: Rich claims that feed the authorization policy.}] Consistent with a zero-trust posture, the per-task decision is driven by attributes rather than by a pre-established trust relationship. The exchange must therefore surface a rich set of claims in a form that the Agent Server, or a third party deciding on its behalf such as an Authorization Server, can evaluate against policy.
    \end{description}
\end{description}

\section{How A2A authenticates agent clients today}
\label{sec:a2a-authn-today}

The Agent2Agent (A2A) protocol~\citep{a2aprotocol} is an open standard for communication between AI agents. 
A2A treats a remote agent as an \emph{opaque} HTTP-based application and reuses the same authentication machinery as any web API, keeping authentication concerns entirely separate from the A2A message content~\citep{a2aenterprise}. In other words, A2A payloads, such as JSON-RPC messages, do not carry client credentials. Instead, client authentication is established via the transport/HTTP layer. 

The A2A documentation~\citep{a2aenterprise} describes the resulting authentication model through the following principles:

\begin{itemize}
    \item \textbf{Advertised schemes}: An Agent Server tells prospective clients how to authenticate by listing the schemes it accepts under \inlinecode{securitySchemes} in its Agent Card, following the OpenAPI Specification's model.  
    A2A supports multiple \textbf{Agent Card discovery mechanisms}, including direct retrieval from the Agent Server's well-known URI, discovery through a registry or catalog, and direct configuration of the Agent Card or its location~\citep{a2aspec}. In registry-assisted discovery, an Agent Server, or its operator, publishes its Agent Card, or a reference to its authoritative Agent Card, to an \textbf{Agent Registry}.
    \item \textbf{Credentials issued outside A2A}: The protocol does not define how a client comes to hold a token or key. The Agent Client must get it beforehand by other means, for instance by running an OAuth 2.0 flow or by receiving an API key over a secure channel.
    \item \textbf{Transport in HTTP headers}: The client must present its credential in the HTTP header that the selected scheme prescribes, such as \inlinecode{Authorization: Bearer <TOKEN>} for a bearer token or \inlinecode{API-Key: <KEY\_VALUE>} for an API key.
    \item \textbf{Checks on each request}: The Agent Server must verify the header credential on every call it receives. When it rejects a call because authentication fails or credentials are missing, it should answer with a standard status code:
    \begin{itemize}
        \item \inlinecode{401 Unauthorized} when no acceptable credential is presented, in which case the response should carry a \inlinecode{WWW-Authenticate} header naming the methods the server accepts;
        \item \inlinecode{403 Forbidden} when the client is successfully authenticated but is not allowed to carry out that action.
    \end{itemize}
    \item \textbf{Further credentials during a task}: A running task may require access to another system, for example a tool used for the user. In that case the Agent Server signals that it needs more from the client, which acquires the extra credential outside A2A (again, possibly through OAuth) and returns it so that the task can resume.
\end{itemize}

Because the Agent Card aligns with the OpenAPI Specification~\citep{openapi}, the authentication schemes an Agent Server can declare are exactly the OpenAPI security scheme types:
\begin{itemize}
    \item \inlinecode{apiKey}: a shared secret sent in a header, query parameter, or cookie;
    \item \inlinecode{http}: an HTTP authentication scheme from the IANA registry, in practice \inlinecode{basic} (a shared username/password) or \inlinecode{bearer} (a token obtained beforehand);
    \item \inlinecode{oauth2}: an OAuth 2.0 flow that issues an access token, which is then presented as an \inlinecode{http} bearer token;
    \item \inlinecode{openIdConnect}: OpenID Connect, which is a discovery layer on top of \inlinecode{oauth2};
    \item \inlinecode{mutualTLS}: client-certificate authentication at the TLS layer.
\end{itemize}

For the purpose of authenticating an Agent Client, these five reduce to fewer distinct cases. \inlinecode{apiKey} and \inlinecode{http basic} are static shared secrets with no standard issuance, rotation, or holder binding; \inlinecode{http bearer} is not a self-contained mechanism but the way a token already obtained is transmitted,  the token itself is issued typically by \inlinecode{oauth2}; and \inlinecode{openIdConnect} interactive user-authentication flows do not fit the use case under study in this paper. What remains as the applicable, standardized, non-human authentication protocol to fit our use case is \inlinecode{oauth2},  specifically its machine-to-machine Client Credentials grant, with \inlinecode{mutualTLS} available as one of the ways a client authenticates within that grant (Table~\ref{tab:authmethods}). We therefore take the OAuth 2.0 Client Credentials grant as the representative example in the rest of this section.

\subsection{Agent client authentication in A2A with OAuth 2.0 Client Credentials grant}
\label{sec:limitations}
OAuth 2.0 Client Credentials Grant~\citep{rfc6749} is a machine-to-machine (M2M) authorization protocol where a deployed service calls another service on its own behalf with no human in the loop. The client authenticates directly to the Authorization Server using its own credentials (a \verb|client_id| and a \verb|client_secret|, or a stronger variant such as \verb|private_key_jwt| or mTLS) and receives an access token in return.

\begin{figure}[!htbp]
\centering
\includegraphics{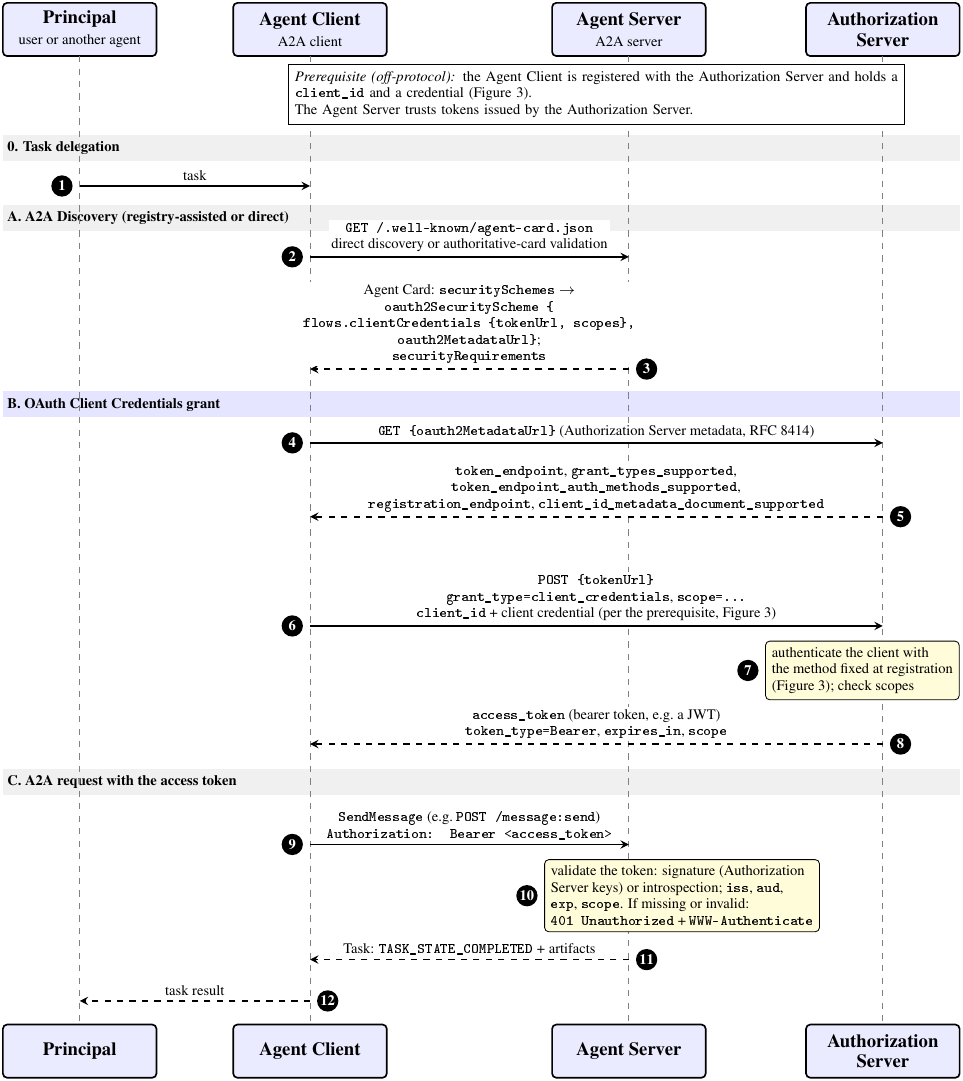}
\caption{Agent Client authentication in A2A today with the OAuth 2.0 Client Credentials grant~\citep{rfc6749}. The Agent Card declares the required scheme and points to the Authorization Server metadata, which declares how the client must authenticate. The Agent Client obtains an access token outside the A2A protocol (off-protocol) and presents it in the HTTP \texttt{Authorization} header of each A2A request. The registration prerequisite is shown in Figure~\ref{fig:client-registration}. Registry-assisted Agent Server discovery may precede the direct Agent Card retrieval.}
\label{fig:a2a-oauth}
\end{figure}

Figure~\ref{fig:a2a-oauth} shows how the Client Credentials grant combines with A2A. The exchanges that are part of the A2A protocol (in-protocol) are highlighted in grey, and those that are outside it and part of the OAuth protocol (off-protocol) are highlighted in blue. 

\begin{figure}[!htbp]
\centering
\includegraphics{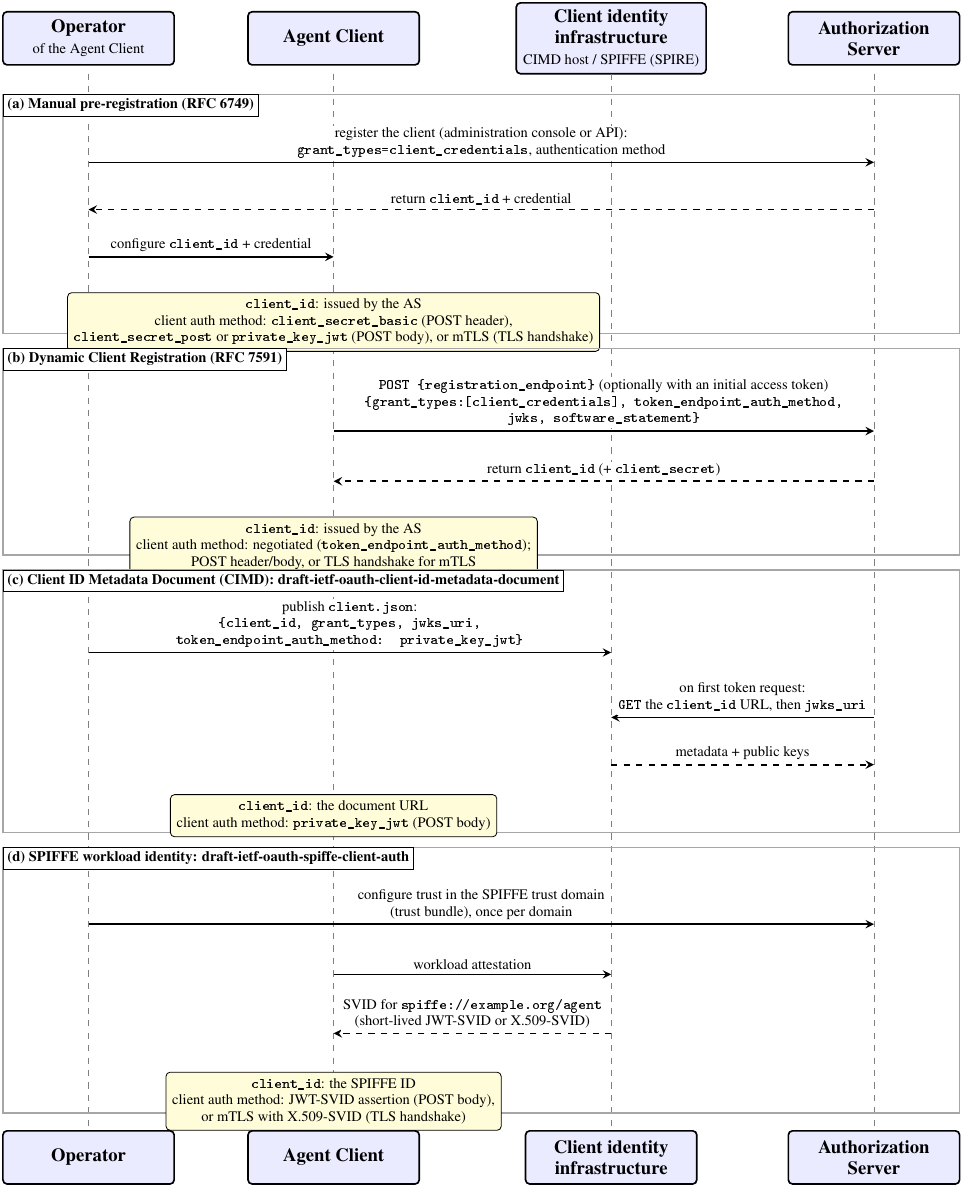}
\caption{How the Agent Client obtains a \texttt{client\_id} and a credential at the Authorization Server before using the Client Credentials grant of Figure~\ref{fig:a2a-oauth}. All four options take place outside the A2A protocol. (a) Manual pre-registration by an operator~\citep{rfc6749}; (b) Dynamic Client Registration~\citep{rfc7591}; (c) Client ID Metadata Document, where the \texttt{client\_id} is an HTTPS URL that the Authorization Server dereferences~\citep{cimd}; (d) SPIFFE, where the \texttt{client\_id} is the workload's SPIFFE ID and the credential is an SVID verified against the trust domain's bundle~\citep{spiffeclientauth}. The yellow note in each panel summarizes the resulting \texttt{client\_id} and the client authentication method.}
\label{fig:client-registration}
\end{figure}

The prerequisite of the flow depicted in Figure~\ref{fig:a2a-oauth} is that the Agent Client must hold a \texttt{client\_id} and a credential that the Authorization Server can verify. The Agent Client's identifier and credential are established outside A2A and are tied to a specific Authorization Server. Figure~\ref{fig:client-registration} shows the four options available today:
\begin{itemize}
    \item \textbf{Pre-registration.} An operator registers the Agent Client manually, for example in the Authorization Server's administration console, and configures the resulting \texttt{client\_id} and credential (a \texttt{client\_secret}, or a registered public key or certificate) in the agent. This is the only option foreseen by the MCP extension for the Client Credentials grant, which requires pre-registered credentials, ``typically established out-of-band through administrative channels'', and does not use Dynamic Client Registration~\citep{mcpclientcredentials}.
    \item \textbf{Dynamic Client Registration}~\citep{rfc7591}. The Agent Client sends its metadata (grant types, authentication method, public keys, optionally a signed software statement) to the Authorization Server's \texttt{registration\_endpoint} and receives a \texttt{client\_id}, and possibly a \texttt{client\_secret}. Authorization Servers often restrict this endpoint, for example with an initial access token.
    \item \textbf{Client ID Metadata Document (CIMD)}~\citep{cimd}. The \texttt{client\_id} is an HTTPS URL at which the Agent Client's operator publishes a JSON document with the client's metadata, including its public keys (\texttt{jwks\_uri}). There is no registration call: the Authorization Server fetches the document the first time it sees the \texttt{client\_id}, and the Agent Client authenticates with \texttt{private\_key\_jwt}~\citep{rfc7523}; shared secrets are not allowed. MCP recommends this option when client and server have no prior relationship~\citep{mcpauth}. 
    \item \textbf{SPIFFE}~\citep{spiffe_overview,spiffeclientauth}. The \texttt{client\_id} is the SPIFFE ID of the agent workload (e.g.\ \texttt{spiffe://example.org/agent}). The credential is an SVID that the SPIFFE infrastructure (e.g.\ SPIRE) issues after attesting the workload: a short-lived JWT-SVID used as a signed client assertion, or an X.509-SVID used for mutual TLS~\citep{rfc8705}. The Authorization Server verifies it against the trust bundle of the SPIFFE trust domain, configured once per domain, so no client secret needs to be distributed. Depending on the Authorization Server, a registration record may still be needed for each SPIFFE ID.
\end{itemize}

Whichever option issues the \texttt{client\_id}, the Agent Client proves possession of its credential to the token endpoint using one of the OAuth client-authentication methods~\citep{rfc6749,rfc7523,rfc8705} (the \texttt{token\_endpoint\_auth\_methods\_supported} values). These methods differ in their trust model and in where the proof travels, and each registration flow supports only some of them. Table~\ref{tab:authmethods} maps them out.

\begin{table}[H]
\centering
\renewcommand{\arraystretch}{1.3}
\footnotesize
\begin{tabular}{@{}>{\raggedright\arraybackslash}p{3.4cm} >{\raggedright\arraybackslash}p{2.0cm} >{\raggedright\arraybackslash}p{3.0cm} cccc@{}}
\toprule
& & & \multicolumn{4}{c}{\textbf{Registration flow}} \\
\cmidrule(l){4-7}
\textbf{Client auth method} & \textbf{Trust model} & \textbf{Where the proof travels} & \textbf{(a)} & \textbf{(b)} & \textbf{(c)} & \textbf{(d)} \\
\midrule
\texttt{client\_secret\_basic} & shared secret & token-request \texttt{Authorization} header & $\bullet$ & $\bullet$ & & \\
\texttt{client\_secret\_post}  & shared secret & token-request body (the secret) & $\bullet$ & $\bullet$ & & \\
\texttt{client\_secret\_jwt}   & shared secret (HMAC) & token-request body (signed \texttt{client\_assertion}) & $\bullet$ & $\bullet$ & & \\
\texttt{private\_key\_jwt}     & key pair (proof of possession) & token-request body (signed \texttt{client\_assertion}) & $\bullet$ & $\bullet$ & $\bullet$ & $\bullet$ \\
\texttt{tls\_client\_auth}, \newline \texttt{self\_signed\_}\-\texttt{tls\_client\_auth} & client certificate (proof of possession) & TLS handshake carrying the request & $\bullet$ & $\bullet$ & & $\bullet$ \\
\bottomrule
\end{tabular}
\caption{OAuth client-authentication methods for the Client Credentials grant: their trust model, where the proof travels, and which registration flow of Figure~\ref{fig:client-registration} supports each, where (a) is pre-registration, (b) Dynamic Client Registration, (c) CIMD, and (d) SPIFFE. Shared-secret methods require a registration handshake, so they are unavailable to the registration-light flows (c) and (d); \texttt{private\_key\_jwt} is the only method available in all four.}
\label{tab:authmethods}
\end{table}

The access token the Agent Client subsequently presents to the Agent Server (step~9 of Figure~\ref{fig:a2a-oauth}) is a separate, later step: a bearer token sent in the A2A request's \texttt{Authorization} header.

\section{Alternative Solutions}
\label{sec:alternatives}
A2A supports the client authentication mechanisms that OpenAPI security schemes describe and Section~\ref{sec:a2a-authn-today} examined those. Other mechanisms for authenticating a client to an HTTP server exist today: HTTP Message Signatures is a published IETF standard that does not itself define agent identity, while AAuth and x401 are still drafts. For completeness, this section describes them and Section~\ref{sec:requirements-assessment} compares them with the three requirements of Section~\ref{sec:requirements} and with the extension we propose. All three work at the HTTP layer, with requirements and proofs carried in HTTP headers.

\subsection{HTTP Message Signatures}
HTTP Message Signatures~\citep{rfc9421} is a published IETF standard (RFC~9421) that defines how to create and verify a digital signature over selected parts of an HTTP request or response. The signer chooses the \emph{covered components}, such as the method, authority and path of the request (derived components) and named header fields, and lists them in a \texttt{Signature-Input} field together with signature parameters: \texttt{created} and \texttt{expires} timestamps, a \texttt{nonce}, a key identifier (\texttt{keyid}), an algorithm, and an application-specific \texttt{tag}. The signature itself travels in a \texttt{Signature} field, and a message may carry several labeled signatures. A recipient that wants a signed message can indicate which components and parameters it expects in an \texttt{Accept-Signature} field. \\
The standard registers signing algorithms and the components and parameters that may be used, but leaves out how keys are distributed, how a \texttt{keyid} is associated with an identity, and how the recipient decides to trust the signer. These are defined by the applications built on it, among them AAuth and x401 described below. 

\subsection{AAuth}
AAuth~\citep{aauth} is an Internet-Draft that defines how an agent authenticates to, and obtains authorization from, the HTTP resources it calls. Its starting point is that an agent should carry its own cryptographic identity, rather than receive a separate one from every server it uses. Each agent is named by an identifier of the form \texttt{aauth:local@domain} and holds a signing key pair. An \emph{agent provider} issues the agent an \emph{agent token}: a JWT whose \texttt{sub} claim is the agent's identifier and whose \texttt{cnf.jwk} claim is the agent's public key, signed by the provider. The token is thus the provider's attestation that this identifier belongs to this key. No pre-registration with an authorization server or with the targeted resource is needed.

To authenticate, the Agent Client signs every HTTP request it sends with HTTP Message Signatures. On its own, a message signature only proves possession of some key: RFC~9421 carries a key identifier, not the key itself, and says nothing about who the signer is. Therefore, the agent attaches its agent token (JWT) to the request in a \texttt{Signature-Key} header (\texttt{Signature-Key: sig=jwt; jwt="..."}), defined in a companion draft. The resource then (i)~verifies the provider's signature on the agent token, using the provider's keys discovered from a well-known endpoint, which authenticates the binding between identifier and key; and (ii)~checks that the \texttt{cnf.jwk} in the token is the key that signed this request, which proves the sender holds that key. Identity and possession are thereby both established, on every request, without any bearer credential.

If a request does not carry everything the resource needs in order to act on it, the resource responds with an \texttt{AAuth-Requirement} header that names the missing requirement. The draft defines four requirements, in increasing order of what they ask of the agent:
\begin{itemize}
  \item \texttt{agent-token} (HTTP \texttt{401}): the agent's own identity. The agent retries the request presenting its agent token.
  \item \texttt{interaction} (HTTP \texttt{202}): the involvement of the Agent Client's Principal, at a page of the resource. The header carries a URL and a code; the agent directs the person there and polls the \texttt{Location} URL of the pending response. This requirement is authorization rather than authentication.
  \item \texttt{person-token} (HTTP \texttt{401}): the identity of the Agent Client's Principal. The agent obtains a person token for the resource from its \emph{person server}.
  \item \texttt{auth-token} (HTTP \texttt{401} or \texttt{202}): permission to access a scope. The header carries a \emph{resource token}, a JWT issued by the resource that describes the access requested. The agent cannot grant this itself, so it takes the resource token to its person server, which returns an \emph{auth token} approving the access, either directly, or after consulting an \emph{access server} that applies the resource's policy. This requirement is authorization rather than authentication.
\end{itemize}

In every case, requirements and proofs travel in HTTP headers, request by request.

\subsection{x401}
x401~\citep{x401}, in version 0.2.0 at the time of writing, is a draft specification that lets an HTTP server (the \emph{Verifier}) require a credential-based proof before it serves a particular route. Its purpose is to express requirements that HTTP's \texttt{WWW-Authenticate} challenge cannot: proof of residency, membership, accreditation, workload attributes, and the like. It defines no credential format of its own. Instead, the proof request is an OpenID for Verifiable Presentations request~\citep{oid4vp}, carried in the request shape of the W3C Digital Credentials API, with the required credentials and claims expressed in the Digital Credentials Query Language (DCQL).

The exchange runs over three HTTP header fields, each holding a base64url-encoded JSON object, in the following sequence:
\begin{enumerate}
  \item The Agent Client requests a route. If the Verifier requires a proof, it responds with a \texttt{PROOF-REQUEST} header. This carries the Verifier's request for credentials, the DCQL query, a Verifier-chosen nonce and an expiry, ideally signed so that the resulting proof is bound to this Verifier.
  \item The Agent Client does not construct the proof itself. It hands the request to a \emph{Credential Manager}, a wallet, a browser or operating-system component, or a remote service, which selects the matching credentials and produces a presentation.
  \item The Agent Client retries the same route, attaching the presentation in a \texttt{PROOF-RESPONSE} header.
  \item The Verifier checks the presentation and reports the outcome in a \texttt{PROOF-RESULT} header, carrying an error object if the proof fails its policy, for example because of an untrusted issuer, an expired credential, or a stale nonce.
\end{enumerate}

The proof requirement is independent of the HTTP status code: it may accompany a \texttt{401}, another \texttt{4xx}, or even a \texttt{2xx}, and it coexists with any \texttt{WWW-Authenticate} authentication on the same route. To avoid re-presenting credentials on every request, a Verifier may offer an OAuth token endpoint at which the Agent exchanges its presentation for a reusable \emph{Verification Token}~\citep{rfc8693}, presented on later requests either in the \texttt{Authorization} header or in \texttt{PROOF-RESPONSE}. A Verifier may also operate statelessly by encoding the route, policy and expiry it needs into a protected \texttt{nonce}.

The specification states that the credential ``is not, by itself, bound to the Agent'': agent binding is optional.

\section{Why A2A and the alternative solutions do not meet the requirements}
\label{sec:requirements-assessment}
We can assess the available mechanisms directly against the three requirements of Section~\ref{sec:requirements}: step-up authentication (R1), authentication requirement stays with the task, and the proof binds to the task (R2), and a rich set of identity and context claims, split into dynamic, context-dependent attributes (R3a) and attributes that feed the authorization policy (R3b). Table~\ref{tab:req-coverage} summarizes the result. \\The OAuth~2.0 Client Credentials registration flows (Section~\ref{sec:a2a-authn-today}) differ in how the client is registered with the Authorization Server, but all share the same architectural shape, a bearer token obtained outside the A2A protocol and presented in an HTTP header to the resource server. 

\begin{table}[H]
\centering
\renewcommand{\arraystretch}{1.3}
\footnotesize
\begin{tabular}{@{}p{5.6cm} cccc@{}}
\toprule
\textbf{Mechanism} & \textbf{R1} & \textbf{R2} & \textbf{R3a} & \textbf{R3b} \\
 & \scriptsize step-up & \scriptsize async & \scriptsize context-dependent attributes & \scriptsize claims that feed policy \\
\midrule
\multicolumn{5}{@{}l}{\emph{OAuth 2.0 Client Credentials Grant with}} \\
\quad Pre-registration & No & No & No & No \\
\quad Dynamic Client Registration (DCR) & No & No & No & Partial \\
\quad Client ID Metadata Document (CIMD) & No & No & No & Partial \\
\quad SPIFFE & No & No & No & No \\
\midrule
\multicolumn{5}{@{}l}{\emph{Alternative Solutions}} \\
\quad HTTP Message Signatures & No & No & No & No \\
\quad AAuth & Partial & No & No & Partial \\
\quad x401 & Yes  & No & Yes & Yes \\
\midrule
\textbf{Our A2A extension work} & Yes & Yes & Yes & Yes \\
\bottomrule
\end{tabular}
\caption{Coverage of the requirements (Section~\ref{sec:requirements}) by existing mechanisms. ``Partial'' means that the requirement is met with limitations explained in the text. The OAuth~2.0 Client Credentials registration flows differ only in how the client is registered with and authenticates to the Authorization Server; all share the same bearer-token-in-header shape and none meets R1, R2 or R3a. DCR and CIMD meet R3b only partially, through registration-time metadata. The other off-protocol mechanisms (HTTP Message Signatures, x401, AAuth) are described in Section~\ref{sec:alternatives}.}
\label{tab:req-coverage}
\end{table}

A2A itself lets an Agent Server signal, during a task, that further credentials are needed (Section~\ref{sec:a2a-authn-today}). This signal is not an authentication mechanism of its own, which is why Table~\ref{tab:req-coverage} has no row for it: it tells the Agent Client to obtain a credential, typically for a different system or service, through a process outside A2A, and to return with it. The credential is therefore obtained off-protocol by one of the mechanisms assessed in the table and inherits their assessment. The signal does raise a need during a task, but it does not let the Agent Server state a requirement about the Agent Client's own identity in a verifiable form (R1); the credential that comes back is a bearer token that is neither bound to the task nor consumed by it (R2); and it conveys no claims about the Agent Client (R3).

\paragraph{Rationale for the DCR and CIMD ratings.} Dynamic Client Registration~\citep{rfc7591} and Client ID Metadata Documents~\citep{cimd} can carry attributes beyond an identifier: DCR in the registration metadata, including a signed software statement, and CIMD in a document the client publishes. These are registration-time or published metadata that the Authorization Server consumes, not attributes presented at interaction time and specific to a transaction, so R3a is not met. R3b is met only partially: these attributes do reach a party that evaluates them against policy, since the Authorization Server does so when it issues the token, but they are limited to the client metadata and software statement that the Authorization Server understands rather than an open, rich set of claims about the agent, and in CIMD the document is self-asserted unless verified by other means.

\paragraph{Rationale for the HTTP Message Signatures ratings.} HTTP Message Signatures~\citep{rfc9421} meet none of the requirements. They authenticate a single HTTP message, but define no mechanism for the server to raise the identity or claim requirements dynamically during an ongoing task (R1). They have no notion of a task or its state: the signature belongs to one HTTP message, not to an A2A \texttt{task\_id} spanning disconnected and resumed transactions (R2). They define no claim model for the identity and context of an agent, such as owner, model, TEE, SBOM/AIBOM or accreditation (R3a). They provide integrity and authenticity of the signed HTTP components, but no rich attributes that an Agent Server, or an Authorization Server acting for it, could use as input to an authorization decision (R3b).

\paragraph{Rationale for the AAuth ratings.} R1 is met only partially. A resource may answer a request that already carries an auth token with a new \texttt{requirement=auth-token}, but that raises the \emph{authorization} requirement (the scope), not the identity requirement: the agent token is presented in full on every request, its claims are fixed by the agent provider, and the draft defines no way to demand a stronger or additional identity proof mid-interaction. R2 is not met. The deferred \texttt{202} response holds a single pending invocation server-side while the agent polls, which is the closest any alternative comes to R2, but it is bound to one HTTP invocation under a resource token the draft limits to minutes, not to a task that may run for hours or be resumed after the agent goes offline; and the resulting auth token is reusable across requests rather than consumed by one task, so a token obtained for task T123 can equally be presented for task T456. R3a is not met. Agent-token claims are decided and vouched for by the agent provider; a resource cannot request specific claims, and the draft defines no attribute vocabulary, attestation, enclave or workload claims are explicitly left to companion specifications, and unrecognized claims must be ignored. There is no selective disclosure. R3b is met only partially: the fixed identity claims an auth token carries (subject, groups, roles) can feed an authorization decision, subject to the same limitations.

\paragraph{Rationale for the x401 ratings.} x401~\citep{x401} meets R1, R3a and R3b but not R2. R1: a Verifier can answer a request with a \texttt{PROOF-REQUEST} header on any response, including a successful one, and so can raise its credential requirement, such as an additional identity attribute or a stronger credential, at any point in the interaction. R2: x401 binds a proof to the single HTTP request that solicited it, through the nonce the Verifier issued for that request, and one-time use of the nonce is optional. Beyond that request, satisfaction is designed to be reused: the \texttt{request\_id} identifies a reusable proof template, not a task, and a Verification Token lets a satisfied requirement apply to later routes. The requirement is thus conveyed in the response to one HTTP request rather than held as the state of a task the agent may leave and resume. To meet R2, the requirement would have to be issued per task and held as part of its state, with a fresh, single-use challenge whose association with the task the Verifier keeps, so that a proof produced for task T123 cannot satisfy the requirement of task T456. The task identifier itself need not appear in the signed proof: the per-challenge nonce, held by the Verifier together with the task, provides this binding (Section~\ref{subsec:findings}, F3). R3a and R3b: the \texttt{PROOF-REQUEST} can ask for Digital Credentials, with the credential requirements expressed in the underlying credential query (DCQL within an OpenID4VP request~\citep{oid4vp}). The request can therefore select credentials and claims that represent context such as the model, TEE, accreditation, or SBOM/AIBOM (R3a), and the verified result can serve as input to the authorization policy (R3b), assuming that suitable credential schemas and issuers exist.

\section{Our proposal: task-bound claim-rich agent client authentication for A2A}
\label{sec:proposal}

We propose an extension to the A2A protocol that lets an Agent Server verify the identity of an Agent Client before it fulfills a request, without leaving the A2A message channel. When the Agent Server needs to authenticate the client, it issues an identity challenge, and the Agent Client answers with a cryptographic proof of its identity; both messages travel in-protocol, inside the \texttt{message.metadata} fields of ordinary A2A messages.

The authentication challenge and proof follow OpenID for Verifiable Presentations (OID4VP)~\citep{oid4vp}, with the credential expressed in the \texttt{dc+sd-jwt} format: the Agent Server's challenge is an OID4VP Authorization Request, and the Agent Client's proof is an OID4VP Authorization Response. 

\begin{figure}[!htbp]
\centering
\includegraphics{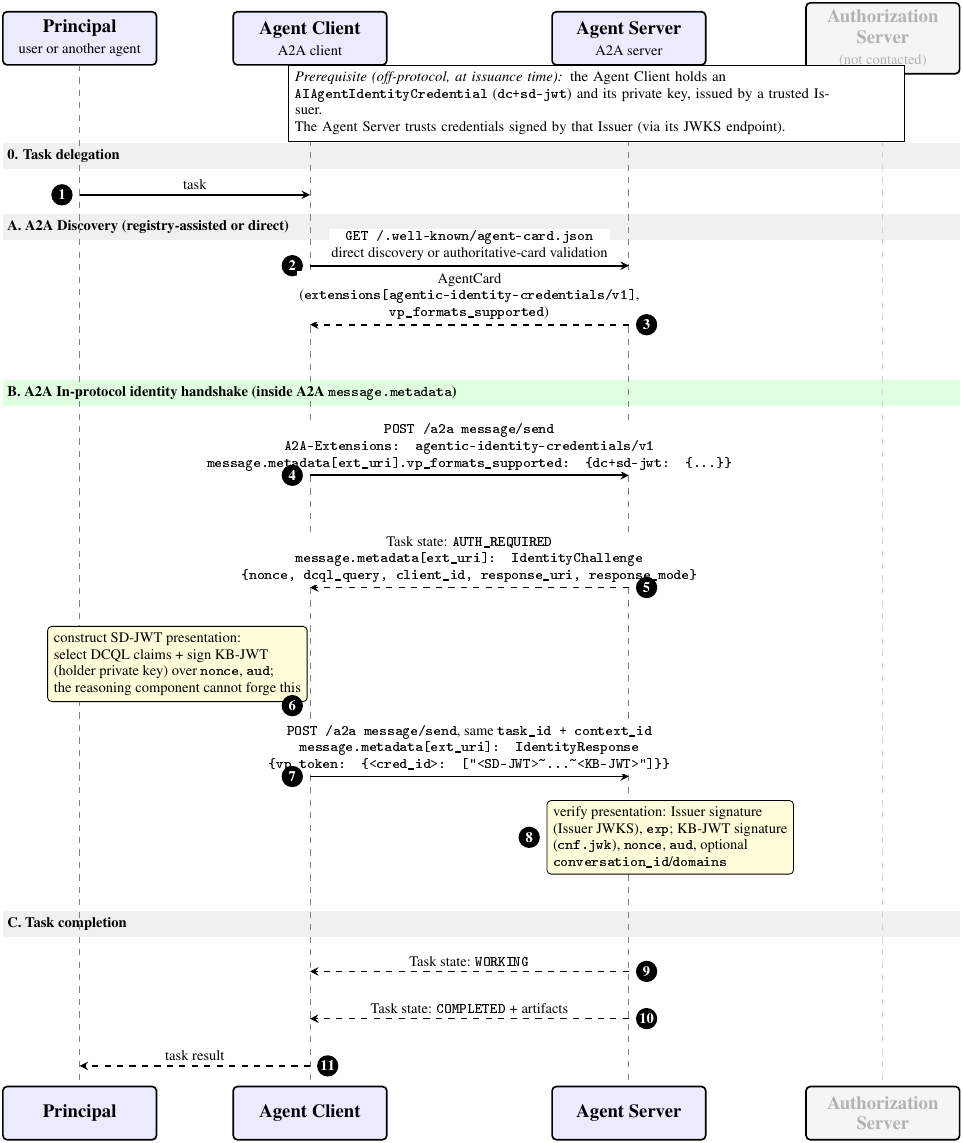}
\caption{Agent Client authentication in A2A with the proposed in-protocol identity handshake, drawn for comparison with Figure~\ref{fig:a2a-oauth} (same actors, same positions). The Agent Server (Verifier) issues an \emph{IdentityChallenge} and the Agent Client (Holder) answers with a Verifiable Presentation, both carried inside A2A \texttt{message.metadata} (green, in-protocol). Unlike Figure~\ref{fig:a2a-oauth}, there is no runtime round trip to the Authorization Server (its lifeline is idle): the trust anchor is the Issuer that signed the credential off-protocol, at issuance time. The proof is a KB-JWT signed with the holder private key; the reasoning component (LLM) never holds that key and cannot forge it. The Agent Server may first be selected through the registry-assisted discovery.}
\label{fig:a2a-inband}
\end{figure}

Figure~\ref{fig:a2a-inband} shows the resulting flow, drawn for direct comparison with the OAuth flow of Figure~\ref{fig:a2a-oauth}.

\subsection{Agent identity lifecycle}
\label{subsec:lifecycle}
The handshake in Figure~\ref{fig:a2a-inband} assumes the Agent Client already holds a credential to present. That credential is issued ahead of time and then presented at request time. An Agent Client credential therefore passes through four normative phases, of which only the last two occur during the A2A exchange:
\begin{enumerate}
    \item Issuance. Trusted issuer attests agent properties, binding them cryptographically to the Agent Client public key via an issuance protocol, for example the OID4VCI~\citep{oid4vci} Pre-Authorized Code Flow or any equivalent SD-JWT-VC issuance mechanism. Result: AIAgentIdentityCredential.
    \item Storage. Agent Client stores issued credential and holder private key in secure, durable storage, available at handshake time.
    \item Presentation. This phase occurs during the A2A handshake, when the Agent Client answers the Agent Server's Identity Challenge. The Agent Client does three things. First, it selects from its credential exactly the claims the Agent Server asked for, expressed as a DCQL query~\citep{oid4vp}. Second, it assembles those claims into an SD-JWT Presentation~\citep{sdjwt}, which discloses the selected claims and nothing else. Third, it proves that it, and not some other party replaying a captured credential, is the legitimate holder: it appends a Key Binding JWT (KB-JWT)~\citep{sdjwt} signed with its holder private key and bound to the Agent Server's fresh \verb|nonce| and \verb|client_id| (carried as the KB-JWT \verb|aud|). Optionally, the Agent Client further narrows where the presentation may be accepted by adding a \verb|conversation_id| claim (the A2A \verb|context_id|, tying the presentation to one conversation) and a \verb|domains| claim (the set of Agent Servers allowed to accept it).
    \item Verification. The Agent Server checks the presentation before doing any work: it validates the issuer's signature on the SD-JWT (against the issuer's JWKS), the KB-JWT signature (against the holder key bound in the credential), and the \verb|nonce|, \verb|aud|, and optional \verb|conversation_id| and \verb|domains| claims. Only if every check passes does it proceed to the task.
\end{enumerate}

\subsection{Assumptions}
\label{subsec:assumptions}
The soundness of this mechanism rests on a number of assumptions about the environment in which the agents operate. We make them explicit here:
\begin{itemize}
    \item {No human in the loop at runtime.} Any consent or authorization decision occurs at issuance time; the presentation handshake itself is fully autonomous.
    \item {Issuer trust.} The Agent Server can decide whether to trust the Issuer of a presented credential and can obtain that Issuer's signing key (via its JWKS endpoint). This does not require the Agent Client and the Agent Server to share an operational domain: trust is configured per Issuer, or per root authority that accredits Issuers, so that an Agent Server can accept a credential from an Issuer it has never interacted with through a chain of trust (exercised by the chain-of-trust tests of Section~\ref{subsec:refTests}). Trust is thus established once per Issuer or root rather than once per agent, which is what allows agents with no prior relationship to authenticate. Which Issuers or roots a deployment accepts, and the trust frameworks or trust lists that govern that choice, are outside the scope of the mechanism. Every agent is bound to a responsible Subject (Legal or Natural Person).
    \item {Secure holder-key custody.} The client agent stores its holder private key and credential in secure, durable storage; the key is never exposed to the reasoning (LLM) component.
    \item {A standardized identity data model.} Issuers and verifiers agree on a common claim schema for agent identity (e.g. converging on ITU-T X.aiidm)~\citep{xaiidm}.
    \item {Authenticated, confidential transport.} All exchanges run over TLS; the in-protocol channel provides application-layer identity, not transport secrecy.
    \item {Verifiable revocation.} A status mechanism (e.g. Token Status List~\citep{tokenstatuslist}) is reachable so verifiers can detect revoked or suspended credentials.
\end{itemize}

\subsection{Reference implementation}
\label{subsec:refimpl}

To show that the proposal is practical we provide a reference implementation with three parts. First, a written protocol specification~\citep{refimpl-spec} that defines the in-protocol handshake precisely enough for others to build compatible agents. Second, a \emph{Python SDK}~\citep{refimpl-sdk} that implements the handshake for both roles, the Agent Client (Holder) that presents its credential and the Agent Server (Verifier) that checks it. Third, two \emph{demonstrations} that exercise the SDK: an offline simulation~\citep{refimpl-sim} used for automated testing, and a live multi-agent scenario~\citep{refimpl-adk} built on Google's Agent Development Kit (ADK)~\citep{adk}, in which real agents complete the handshake over A2A. We evaluate both in Section~\ref{subsec:refTests}.

\subsection{Evaluation}
\label{subsec:refTests}
We evaluated the reference implementation for correctness, not performance. The offline simulation runs 425 automated tests~\citep{refimpl-tests} at three levels. 26 unit tests check SD-JWT issuance, holder key binding, Token Status List decoding, the binding of the Agent Server's client identifier to its Agent Card, and the relaying of challenges. 389 conformance tests trigger every error code in the specification and check its verification order, the session and step-up rules, the retention and once-only release of the Initial Request, the A2A v1.0 wire format, issuer key discovery, DCQL evaluation, the token-exchange profile and the channel binding of presentations. 10 end-to-end tests run multi-agent scenarios, including credential revocation, chain-of-trust verification and a step-up challenge relayed across two agents. All 425 tests pass. Section~\ref{subsec:threats} relates the tests to the threats they address. The ADK demonstration~\citep{refimpl-adk} shows the same handshake working between LLM-driven agents communicating over the A2A protocol. We leave performance evaluation to further work.

\section{Security Analysis}
\label{sec:conditions}
Section~\ref{sec:requirements-assessment} showed that neither the OAuth~2.0 flows that A2A supports today nor the alternative mechanisms of Section~\ref{sec:alternatives} fulfill all three requirements R1--R3 of Section~\ref{sec:requirements}, whereas the in-protocol Agent Client authentication proposed in Section~\ref{sec:proposal} fulfills all three. This section analyzes whether it does so without weakening security. Moving the exchange into the A2A messages brings the authentication material closer to the agent's reasoning component, which can be manipulated through prompt injection. An off-protocol mechanism keeps that material out of the reasoning component's reach by construction. The in-protocol mechanism must therefore achieve the same separation by design. We express this separation as two conditions, which align with current industry practice for the design of secure agents~\citep{agentdesignpatterns,googlesecureagents}:
\begin{itemize}
\item \textbf{C1:} the identity proof is produced only by a deterministic signing component, never by the reasoning component (LLM), and the reasoning component never holds the key that produces it;
\item \textbf{C2:} the Agent Server processes the task only after the authentication exchange has completed, and that exchange stays separate from the task content.
\end{itemize}

C1 and C2 are stated as design conditions. To obtain security guarantees, we proceed in five steps. We establish the system and trust model (Section~\ref{subsec:trustmodel}) along with two attacker classes (Section~\ref{subsec:threatmodel}). We then state six security properties that refine the design conditions C1 and C2 (Section~\ref{subsec:properties}) along with their mapping to requirements R1 and R2 (Section~\ref{sec:requirements}). We verify these properties in a symbolic model with the ProVerif protocol verifier, for an unbounded number of agents and sessions, and we check by mutation that each verification step of the protocol is necessary (Section~\ref{subsec:formal}). We then relate the results to concrete threats, the clauses of the specification~\citep{refimpl-spec} that mitigate them, and the tests of the reference implementation~\citep{refimpl-tests} that exercise them (Section~\ref{subsec:threats}). Section~\ref{subsec:residual} closes with the residual risks and the limits of the analysis. The analysis covers the single-hop protocol: one Agent Client authenticating to one Agent Server, including step-up and the Authenticated Task Session. It addresses the authentication core of the proposal, that is, conditions C1 and C2 and requirements R1 and R2. The selection of claims and their comparison with what the Agent Server requires (R3) are not represented in the symbolic model; they rest on the specification and the test suite, and the corresponding threat (T14) is discussed in Sections~\ref{subsec:threats} and~\ref{subsec:residual}. Multi-hop delegation is out of scope (Section~\ref{sec:usecase}).

\subsection{System and trust model}
\label{subsec:trustmodel}
The system consists of an Issuer, Agent Clients, and Agent Servers. Each Agent Client is split into two components. The \emph{reasoning component} (the LLM and the agent logic driven by it) decides which Agent Server to contact, what to ask, and whether to answer a challenge. The \emph{signing component} is deterministic code, for example a callback, a middleware, or a tool, that holds the holder private key. It builds the presentation and signs the KB-JWT. The Agent Server runs the verification steps of the specification before it releases the task to its own business logic. Table~\ref{tab:trustboundaries} records what each party is, and is not, trusted for.

\begin{table}[H]
\centering
\renewcommand{\arraystretch}{1.3}
\footnotesize
\begin{tabular}{@{}p{3.5cm} p{5.5cm} p{5.3cm}@{}}
\toprule
\textbf{Party / component} & \textbf{Trusted for} & \textbf{Not trusted for} \\
\midrule
Issuer & signing genuine credentials that bind an agent identity to its holder key; publishing an authentic verification key & --- (root of trust) \\
Signing component (Agent Client) & isolating the holder key; signing a KB-JWT only for a challenge received from the Agent Server it authenticated over TLS & --- \\
Reasoning component (LLM) & deciding \emph{whether} to respond & choosing what is signed; constructing proof material; holding the key \\
Transport (TLS) & confidentiality, integrity, Agent Server authentication & authenticating the Agent Client \\
Task content and prompts & --- & anything \\
Agent Server & executing the verification steps and the task state machine & --- \\
\bottomrule
\end{tabular}
\caption{Trust boundaries. The reasoning component is trusted only to \emph{trigger} a response, never to \emph{produce} the proof.}
\label{tab:trustboundaries}
\end{table}

We assume that the Issuer, the signing component and the holder key store are not compromised, and that the Web PKI authenticates Agent Servers correctly. The Agent Client binds the challenge to the Agent Server it contacted: it accepts a challenge only if its \texttt{client\_id} equals the Agent Card or interface URL that it fixed before the exchange and authenticated over TLS (specification Section~8.1.1). These are assumptions the design relies on, not properties it provides.

\subsection{Attacker model}
\label{subsec:threatmodel}
We adopt the adversary assumption that AP2 makes explicit~\citep{ap2security}: because prompt injection cannot be reliably prevented, \emph{every agent and its reasoning component must be treated as a potential attacker}. Security therefore cannot rest on agent behavior. It must rest on cryptography and on the protocol's state machine. We consider two attacker classes.

\paragraph{Attacker $\mathcal{A}_0$.} A Dolev--Yao network attacker~\citep{dolevyao} that can read, replay, reorder, block and inject messages, limited only by the cryptographic primitives. In addition, $\mathcal{A}_0$:
\begin{itemize}
    \item fully controls the reasoning component of every Agent Client. It chooses which Agent Server the client contacts, the request content, every later message on the task, and when a challenge is answered. It cannot read the holder key or choose what the signing component signs. This captures an agent manipulated through prompt injection, treated as the default case rather than an edge case;
    \item holds genuine credentials, issued by the Issuer, for agent identities of its own (malicious Agent Clients);
    \item operates Agent Servers with valid certificates and \texttt{client\_id} values of its own (malicious Agent Servers), and can open TLS connections to every Agent Server;
    \item knows every task identifier.
\end{itemize}

\paragraph{Attacker $\mathcal{A}_1$.} $\mathcal{A}_0$ extended with \emph{presentation leakage}: every presentation (credential, disclosures and KB-JWT) that the signing component produces becomes known to the attacker as soon as it is produced. In the in-protocol design the presentation travels in the A2A message metadata, which the agent runtime handles. Depending on the deployment, it may reach the reasoning component's context, logs, or middleware. $\mathcal{A}_1$ is the conservative assumption that it always leaks. An off-protocol bearer token that leaks in the same way can be replayed until it expires.

The attacker does not compromise the Issuer, the signing component, the holder key store or the Web PKI, and side channels are out of scope. We treat resource exhaustion separately in Section~\ref{subsec:threats}.

\subsection{Security properties}
\label{subsec:properties}
Table~\ref{tab:properties} states the properties we require. Agreement is used in the sense of Lowe~\citep{lowe97}. \emph{Injective} agreement additionally requires that every acceptance by the Agent Server corresponds to a distinct commitment by the Agent Client, which excludes replay. A property is stated for honest Agent Clients and Agent Servers. An Agent Client controlled by the attacker can always authenticate as itself.

\begin{table}[H]
\centering
\renewcommand{\arraystretch}{1.3}
\footnotesize
\begin{tabular}{@{}p{0.6cm} p{2.7cm} p{8.8cm} p{1.9cm}@{}}
\toprule
& \textbf{Property} & \textbf{Statement} & \textbf{Refines} \\
\midrule
P1 & Agent Client authentication & If an Agent Server accepts a presentation of holder $H$ for task $t$ and nonce $n$, then the signing component of $H$ committed to a KB-JWT for this Agent Server, $t$ and $n$ (injective agreement). & C1, R1 \\
P2 & Request integrity & The request that the Agent Server executes under the identity of $H$ is the request that $H$ sent in the session that it authenticated. & C1, C2 \\
P3 & Enforcement before interpretation & The Agent Server executes the business content of a task only after verification on that task has succeeded. & C2 \\
P4 & Session integrity & Every later message that the Agent Server accepts on task $t$ under the identity of $H$ was sent by $H$, although task identifiers are public. & R2 \\
P5 & Step-up authentication & If an Agent Server accepts a step-up presentation of $H$ on task $t$ with nonce $n'$, then $H$ committed to it (injective agreement). & C1, R1 \\
P6 & Agent Client-side agreement & If the signing component of $H$ commits to a KB-JWT for an honest Agent Server, task $t$ and nonce $n$, then that Agent Server issued exactly this challenge in the session that carried $H$'s request. & C1 \\
\bottomrule
\end{tabular}
\caption{Security properties and the condition (C1, C2) or requirement (R1, R2) each refines.}
\label{tab:properties}
\end{table}

P1, P5 and P6 together express C1: no party other than the signing component of $H$ can produce an accepted proof for $H$, and that component signs only for the Agent Server it authenticated. P3 expresses C2. P2 and P4 extend the guarantee from the authentication exchange to the content of the task. For P4 to be meaningful, it must hold even though the attacker knows the task identifier.

\subsection{Formal verification}
\label{subsec:formal}
We model the protocol in the applied pi calculus and verify it with ProVerif~2.05~\citep{proverif}, which proves secrecy and correspondence properties in the symbolic model for an unbounded number of sessions. The model covers an unbounded number of honest and malicious Agent Clients and Agent Servers, each running an unbounded number of tasks.

\paragraph{Model.} TLS is abstracted as a fresh session key that the client encrypts under the certified key of the Agent Server. Messages are then encrypted under that session key. This gives confidentiality, integrity and Agent Server authentication, but no client authentication. A certificate table maps each \texttt{client\_id} to its TLS key, which models the Web PKI together with the Agent Card binding of the specification (Section~8.1.1). A credential is an Issuer signature over the agent identity and the holder public key (\texttt{cnf.jwk}). Credentials are public; only the holder key is secret. A KB-JWT is a signature under the holder key over the \texttt{nonce}, the \texttt{aud}, the \texttt{sd\_hash}, and a channel-binding value used only in one variant (below). The Agent Server allocates a fresh task identifier, which it publishes to the attacker, retains the business content of the Initial Request, and issues a fresh nonce per challenge. It accepts the Identity Response on any TLS connection, checks the issuer signature, \texttt{sd\_hash}, nonce and audience, and binds the Authenticated Task Session to the connection on which the response arrived (specification Section~5.5). It then releases the retained request, accepts later messages on the bound connection, and runs a step-up challenge on it. The reasoning component of each Agent Client is played by the attacker. It supplies the choice of Agent Server, the request and all later messages, while the signing component checks that the \texttt{client\_id} of each challenge equals the Agent Server it authenticated.

\paragraph{Sanity checks.} A correspondence property also holds trivially if the protocol never reaches the events it constrains, for example because of a modeling error. Every run of the model therefore also checks two reachability queries: an honest Agent Client can complete both a step-up and a later task message. The results below are reported only for runs in which both are reachable.

\paragraph{Mutation analysis.} To show that each verification step is \emph{necessary} and not only sufficient, we run variants of the model that remove one safeguard at a time and check that ProVerif finds an attack. We also run the model against $\mathcal{A}_1$, and against $\mathcal{A}_1$ with a candidate hardening: a TLS channel-binding value in the KB-JWT. Table~\ref{tab:formalresults} lists the results.

\begin{table}[H]
\centering
\renewcommand{\arraystretch}{1.25}
\footnotesize
\begin{tabular}{@{}p{5.6cm} c c c c c c c@{}}
\toprule
\textbf{Variant} & \textbf{Att.} & \textbf{P1} & \textbf{P2} & \textbf{P3} & \textbf{P4} & \textbf{P5} & \textbf{P6} \\
\midrule
Specification v0.1 & $\mathcal{A}_0$ & \checkmark & \checkmark & \checkmark & \checkmark & \checkmark & \checkmark \\
Specification v0.1 & $\mathcal{A}_1$ & \checkmark & \checkmark & \checkmark & $\times$ & \checkmark & \checkmark \\
v0.1 + channel binding in KB-JWT & $\mathcal{A}_1$ & \checkmark & \checkmark & \checkmark & \checkmark & \checkmark & \checkmark \\
\midrule
Agent Client skips \texttt{client\_id} check & $\mathcal{A}_0$ & $\times$ & $\times$ & \checkmark & $\times$ & $\times$ & $\times$ \\
Agent Server skips \texttt{aud} check & $\mathcal{A}_0$ & $\times$ & $\times$ & \checkmark & $\times$ & $\times$ & \checkmark \\
Agent Server skips nonce check & $\mathcal{A}_0$ & \checkmark & \checkmark & \checkmark & \checkmark & \checkmark & \checkmark \\
Agent Server skips nonce check & $\mathcal{A}_1$ & $\times$ & $\times$ & \checkmark & $\times$ & $\times$ & \checkmark \\
Nonce reused across tasks & $\mathcal{A}_1$ & $\times$ & $\times$ & \checkmark & $\times$ & \checkmark & \checkmark \\
Session not bound to the connection & $\mathcal{A}_0$ & \checkmark & \checkmark & \checkmark & $\times$ & \checkmark & \checkmark \\
Execution before verification & $\mathcal{A}_0$ & \checkmark & \checkmark & $\times$ & \checkmark & \checkmark & \checkmark \\
\bottomrule
\end{tabular}
\caption{ProVerif results. \checkmark: property proved for an unbounded number of sessions; $\times$: attack found. The first block is the protocol as specified and one hardening; the second block removes one safeguard at a time.}
\label{tab:formalresults}
\end{table}

\subsection{Findings}
\label{subsec:findings}

\paragraph{F1: The specified protocol satisfies P1--P6 against $\mathcal{A}_0$.} Even with a fully compromised reasoning component, malicious Agent Clients and Agent Servers holding valid credentials and certificates, and public task identifiers, no attacker can produce an accepted proof for an honest agent (P1, P5). No attacker can make an Agent Server execute a request that the authenticated agent did not send (P2), or have content executed before verification (P3). No attacker can inject messages into an authenticated task (P4). The signing component commits only to challenges that the intended Agent Server actually issued (P6). The model thus confirms C1 and C2 for the specified protocol.

\paragraph{F2: Under presentation leakage, the Authenticated Task Session can be taken over.} Against $\mathcal{A}_1$, P4 fails. ProVerif finds the following trace. The attacker obtains a presentation that the honest Agent Client has produced but that the Agent Server has not yet consumed. It submits the presentation for the same task over its own TLS connection before the honest copy arrives. The presentation is valid, so the Agent Server accepts it and binds the Authenticated Task Session to the attacker's connection. From then on, it accepts the attacker's messages on the task under the honest agent's identity. Authentication of the original request is not affected (P1 and P2 still hold), and the honest Agent Client's own response is rejected because its nonce has already been consumed. The window is short: the presentation must be used before the honest one arrives, and it is valid for one task only. Unlike a leaked bearer token, it cannot be used for any other task or Agent Server. The fix is to bind the presentation to the connection that carries it. The Agent Client includes a TLS channel-binding value~\citep{rfc9266} as a KB-JWT claim, and the Agent Server checks it against the connection on which the Identity Response arrives. With this check, P4 holds again against $\mathcal{A}_1$ (Table~\ref{tab:formalresults}, third row). The specification draft now defines this hardening as an option that an Agent Server declares in its Agent Card, and the reference implementation tests it, including a leaked presentation that is rejected over another connection. Channel binding prevents the takeover, not interference: a leaked presentation submitted over another connection still consumes the nonce, so the challenge fails and the Agent Client must start a new task. Where channel binding cannot be deployed, the presentation must be kept out of the reasoning component's context and out of logs.

\paragraph{F3: Binding to the task does not require the task identifier in the signed proof.} The KB-JWT does not contain the A2A \texttt{task\_id}. P1 and P6 nevertheless establish agreement on the task, against both $\mathcal{A}_0$ and $\mathcal{A}_1$. The reason is that the Agent Server issues a fresh nonce per challenge and keeps the association between nonce and task in its own state, so the signed nonce identifies the task. What R2 needs is therefore a challenge that is issued per task and whose state the Agent Server holds. A task identifier inside the signed material is not required. Adding it would not prevent the attack of F2, whereas channel binding does.

\paragraph{F4: Every verification step is necessary.} Each mutation in Table~\ref{tab:formalresults} leads to an attack. Without the Agent Client's \texttt{client\_id} check, or without the Agent Server's \texttt{aud} check, the attacker mounts a relay (mix-up) attack. Through a malicious Agent Server that the manipulated reasoning component contacts, it obtains a proof from the honest agent for a challenge of an honest Agent Server, and uses it there for its own request. In the trace for the missing \texttt{client\_id} check, the attacker relays an initial challenge as a step-up challenge and replays the resulting step-up proof as an initial response. Initial and step-up proofs have the same structure, and they are kept apart only by the nonce and the challenge purpose that the Agent Server records. Without channel-bound sessions, a known task identifier suffices to inject messages into an authenticated task. Executing the request before verification violates C2 directly.

\paragraph{F5: The nonce is defense in depth.} Removing the nonce check does not lead to an attack against $\mathcal{A}_0$, because TLS already keeps presentations confidential between the Agent Client and the Agent Server. Against $\mathcal{A}_1$, the same mutation, and a nonce reused across tasks, allow replay: injectivity of P1 fails. The fresh, single-use nonce thus protects exactly in the situation that the threat model treats as realistic, a presentation that leaves the TLS channel.

\subsection{Threats, mitigations and evidence}
\label{subsec:threats}
Table~\ref{tab:threats} relates concrete threats to the mitigating clause of the specification~\citep{refimpl-spec}, to the property of Table~\ref{tab:properties} that covers it, and to the evidence: a model variant of Table~\ref{tab:formalresults}, tests of the reference implementation~\citep{refimpl-tests}, or both. Threats T12--T14 concern time, resources and privacy, which the symbolic model does not capture. For them the evidence is the test suite and the discussion in Section~\ref{subsec:residual}.

\begin{table}[H]
\centering
\renewcommand{\arraystretch}{1.25}
\scriptsize
\begin{tabular}{@{}p{0.45cm} p{3.0cm} p{4.6cm} p{1.1cm} p{4.6cm}@{}}
\toprule
& \textbf{Threat} & \textbf{Mitigation (specification section)} & \textbf{Property} & \textbf{Evidence} \\
\midrule
T1 & Fabricate or alter a credential & Issuer signature verified with a trusted Issuer key; digest checks on every disclosure (7.3.4 steps 3, 6) & P1 & Model (all rows); tests: invalid signature, orphan and duplicate disclosures \\
T2 & Replay a captured presentation & Fresh nonce per challenge, consumed once (7.3.4 step 8, 12.1) & P1, P5 & Model: nonce mutations under $\mathcal{A}_1$; tests: nonce mismatch, replay of a consumed nonce \\
T3 & Reuse a presentation at another Agent Server & \texttt{aud} equals the complete \texttt{client\_id}; optional \texttt{domains} (7.3.4 step 8, 12.6) & P1, P2 & Model: \texttt{aud} mutation; tests: audience mismatch, domain not allowed \\
T4 & Reuse a presentation in another conversation & Optional \texttt{conversation\_id} bound to the A2A \texttt{context\_id} (12.6) & --- & Tests: conversation mismatch \\
T5 & Relay (mix-up): the manipulated reasoning component contacts a malicious Agent Server that relays a genuine challenge & Signing component accepts only a \texttt{client\_id} equal to the Agent Server authenticated over TLS (7.3.4, 8.1.1) & P2, P6 & Model: \texttt{client\_id} mutation; tests: client identifier binding, same-origin and canonical-URL checks \\
T6 & Obtain or misuse the holder key through the reasoning component & Key confined to the signing component, which signs only bound KB-JWTs (C1) & P1, P6 & Model: the attacker controls the reasoning component and never obtains the key \\
T7 & Have the task processed before authentication & Initial Request retained server-side and released exactly once after verification (7.3.2, 7.3.5) & P3 & Model: execution mutation; tests: buffered release, release exactly once under concurrent responses, fail closed when the buffer is missing \\
T8 & Smuggle identity material into business content & Identity Response parts never dispatched; the retained snapshot cannot be changed (7.3.4) & P2, P3 & Tests: unsolicited \texttt{vp\_token} not dispatched; released request is the original \\
T9 & Strip or downgrade the extension & \texttt{required: true} in the Agent Card; requests without the extension rejected (6) & --- & Tests: extension required, header handling \\
T10 & Take over a session with a known or guessed task identifier & Server-allocated 128-bit task identifiers; session bound to the TLS connection (5.5) & P4 & Model: binding mutation; tests: guessed identifier rejected, other connection cannot use the session \\
T11 & Take over a session with a leaked presentation ($\mathcal{A}_1$) & Optional TLS channel binding in the KB-JWT, declared by the Agent Server (12.8; F2) & P4 & Model: $\mathcal{A}_1$ rows; tests: leaked presentation rejected over another connection, step-up bound to the session connection \\
T12 & Use an expired or revoked credential & \texttt{exp}, KB-JWT \texttt{iat} window, Token Status List checked fail-closed (7.3.4 steps 4, 8, 9) & --- & Tests: expired credential, stale \texttt{iat}, revocation, stale status list \\
T13 & Exhaust the Agent Server through pending requests & Bounded retention size, count and lifetime (7.3.2 step 4; 7.3.5) & --- & Tests: oversized request refused, abandoned buffer expires \\
T14 & Track an agent across Agent Servers, or over-disclose claims & Selective disclosure; DCQL minimization (5.2, 12.7) & --- & Residual (Section~\ref{subsec:residual}) \\
\bottomrule
\end{tabular}
\caption{Threats, mitigations, the property of Table~\ref{tab:properties} that covers each, and the evidence. Tests refer to the conformance and integration suites of the reference implementation.}
\label{tab:threats}
\end{table}

\subsection{Residual risks and limits of the analysis}
\label{subsec:residual}

\paragraph{Bounded misuse of the agent's own identity.} A manipulated reasoning component cannot produce a proof for an identity it does not control (F1). It can, however, decline to answer, present the agent's genuine identity at a time the agent's operator did not intend, or disclose any claim that a challenge requests. The signing component then works as an oracle for the agent's own identity towards any Agent Server it is allowed to contact. A policy evaluated by the signing component limits this: an allow-list of Agent Servers and of the claims each one may receive, fixed independently of the reasoning component. As in AP2~\citep{ap2security}, the impact of a compromised agent is thereby confined to the misuse of its own identity.

\paragraph{Presentation leakage.} Where channel binding (F2) is not deployed, deployments must treat a presentation as sensitive between its creation and its consumption. They should not place it in the reasoning component's context, and should not log it.

\paragraph{Time.} The symbolic model has no notion of time. Credential expiry, the KB-JWT \texttt{iat} window, nonce expiry, and the delay before a revocation takes effect are covered by the specification and the test suite (T12), not by the proofs. A revoked credential remains usable until the Agent Server next obtains the status list, so the caching policy for the status list determines that delay.

\paragraph{Linkability.} Every presentation of the same credential carries the same Issuer signature and holder key. Agent Servers that compare presentations can therefore link them to the same agent, even when different claims are disclosed~\citep{sdjwt}. For agent authentication this is often acceptable, because the stable agent identifier is always disclosed. Issuers that need unlinkability across Agent Servers can issue several credentials with distinct holder keys. The model does not capture privacy properties.

\paragraph{Claims and queries.} The model treats a credential as a binding between an identity and a key. It does not represent individual disclosures or DCQL matching. The correctness of claim selection and of the comparison between presented and required claims rests on the specification and the test suite. Defining these semantics precisely remains open (Section~\ref{sec:studylimitations}).

\paragraph{Issuer trust.} The mechanism verifies that a credential was signed by an Issuer the Agent Server trusts; it does not decide which Issuers deserve that trust. An over-broad or misconfigured set of trusted Issuers or roots lets any credential they issue authenticate, so the governance of that set, through trust frameworks, trust lists or the accreditation of Issuers by a root authority, determines the assurance that a verified identity carries. The model treats the Issuer as a single trusted party and does not capture this.

\paragraph{Trusted components and shared infrastructure.} Compromise of the Issuer, of the signing component, or of the holder key store is out of scope. The \texttt{key\_protection\_level} claim lets an Agent Server require hardware-protected keys. Agent Servers that share an origin are distinguished only by their Agent Card or interface path. A compromised peer on the same origin, or compromised hosting infrastructure, remains a residual risk (specification Section~8.1.1).

\paragraph{Symbolic model and implementation.} The proofs hold in the symbolic model, in which cryptographic primitives are perfect. They give no computational guarantee, and they do not show that an implementation follows the specification. The conformance tests of the reference implementation address the latter for the checks listed in Table~\ref{tab:threats}. Multi-hop delegation is out of scope of both the model and this section.

Taken together, the analysis shows that in-protocol Agent Client authentication meets C1 and C2 against an attacker that fully controls the agent's reasoning component. The one weakness found arises only when presentations leak, it affects only the continuation of a session, and channel binding removes it.

\section{Related work}
\label{sec:relatedwork}

\paragraph{Identity for AI agents.} Several works argue that AI agents need identities of their own. Chan et al.~\citep{chan2024ids} propose identifiers for individual instances of AI systems, so that parties interacting with an agent can obtain information about it and hold its operator accountable. The ITU-T work item X.aiidm~\citep{xaiidm} defines an abstract data model for agent identity attributes, which our credential schema aims to converge on. South et al.~\citep{south2025delegation} extend OAuth~2.0 and OpenID Connect with agent-specific credentials, so that a human can delegate limited authority to an agent with clear accountability. These works define what an agent identity should contain and how authority reaches an agent. Our work addresses a complementary question: how an agent proves such an identity to another agent at the moment that agent asks for it, inside the A2A conversation and bound to a task. Credentials of the kinds they describe could be presented through the mechanism proposed here.

\paragraph{OAuth-based authentication of agents and workloads.} The prevailing approach for agents and tools reuses OAuth~2.0. The Model Context Protocol authorizes clients with OAuth~2.0 and asks for broader scopes at runtime by rejecting requests with \texttt{insufficient\_scope}~\citep{mcpauth}, and it has a client credentials extension for machine-to-machine use~\citep{mcpclientcredentials}. Token exchange~\citep{rfc8693} lets a service trade one token for another, and SPIFFE~\citep{spiffe_overview,spiffeclientauth} issues workload identities that can authenticate an OAuth client. Sections~\ref{sec:a2a-authn-today} and~\ref{sec:requirements-assessment} show that these approaches share the shape of a bearer token obtained off-protocol from an Authorization Server and fixed before the interaction, which does not meet R1--R3.

\paragraph{Interaction-time proof requests over HTTP.} x401~\citep{x401} and AAuth~\citep{aauth} let a server request a proof or a credential when a request arrives, and HTTP Message Signatures~\citep{rfc9421} bind a request to a key. They are the closest prior work to ours and are discussed in Sections~\ref{sec:alternatives} and~\ref{sec:requirements-assessment}. They all operate at the HTTP layer, independently of A2A task state. Our mechanism carries the challenge and the proof in the A2A messages and holds the requirement as the state of the task, which is what R2 requires.

\paragraph{Verifiable credentials and presentations.} Our mechanism builds on existing standards for verifiable credentials: SD-JWT~\citep{sdjwt} for selective disclosure and key binding, OpenID for Verifiable Presentations~\citep{oid4vp} for the request and response, OpenID for Verifiable Credential Issuance~\citep{oid4vci} for issuance, and the Token Status List~\citep{tokenstatuslist} for revocation. These standards were designed for wallets that present credentials to relying parties, usually in user-facing flows. We profile them for agent-to-agent use: the challenge and the response travel in A2A message metadata, and a new client identifier prefix binds the Verifier to its Agent Card.

\paragraph{Separating reasoning from proof.} Separating the component that reasons about what is needed from the component that proves it is not specific to identity exchanges between agents. The same separation appears in agent-mediated payment authorization: the Agent Payments Protocol (AP2)~\citep{ap2} adopts the principle of \emph{``verifiable intent, not inferred action''}, anchoring trust to a non-repudiable proof of the user's intent rather than to behavior inferred from the agent's reasoning. Its authorization artifacts (the Checkout and Payment Mandates, carried as cryptographically signed Verifiable Digital Credentials) are signed by a party other than the reasoning component (a human principal or an issuing authority) and assembled into a chain of custody, never freely generated by the agent at the point of use. AP2 also makes explicit the assumption that the agent itself may be an attacker~\citep{ap2security}, which we adopt in Section~\ref{subsec:threatmodel}. Design patterns for securing agents against prompt injection~\citep{agentdesignpatterns} and industry guidance on secure agents~\citep{googlesecureagents} recommend the same principle: untrusted input must not be able to trigger consequential actions, and deterministic controls must enforce the boundaries that the model cannot guarantee. Conditions C1 and C2 apply this principle to authentication.

\paragraph{Formal analysis of authentication protocols.} Formal methods have been applied extensively to the web authentication protocols on which agent authentication currently relies. Fett et al.~\citep{fett2016oauth} analyzed OAuth~2.0 in the Web Infrastructure Model, found new attacks, and proved the fixed protocol secure. The same model has been used to analyze OpenID for Verifiable Credentials, covering issuance and presentation~\citep{hauck2023oid4vc}, and OpenID for Verifiable Presentations over the Digital Credentials API~\citep{oidf2025dcapi}. These analyses consider a human user with a wallet and a browser. Our analysis (Section~\ref{sec:conditions}) instead considers an agent-to-agent exchange in which the attacker fully controls the reasoning component of the presenting agent, and it uses ProVerif~\citep{proverif} with mutation analysis to show that each verification step is necessary. To our knowledge, it is the first formal analysis of in-protocol agent authentication for A2A.

 \section{Limitations of this study}
\label{sec:studylimitations}
This study is scoped to the authentication of the Agent Client within the A2A protocol. It does not cover other protocols, nor authorization (Section~\ref{sec:usecase}), including the semantics of comparing the Verifiable Credentials (VCs) that an Agent Client presents with the claims that an Agent Server requires, that is, how the Agent Server decides whether a presented credential satisfies its requirement. We leave a precise specification of these semantics to future work. The security analysis carries its own limits: it is symbolic rather than computational, it does not prove that an implementation follows the specification, and it assumes a correctly governed set of trusted Issuers. These are collected in Section~\ref{subsec:residual}.

 \section{Further work}
\label{sec:future}
This paper addresses Agent Client authentication. It deliberately does not address the authorization questions that build on top of it; in particular, human-to-agent delegation (whether a Principal actually authorized the agent to act on its behalf) and multi-hop delegation, where authority must be carried and re-verified across a chain of agents. We regard the mechanism proposed here as the necessary first component of any agent-to-agent exchange: a verifiable identity on which those richer delegation and authorization extensions can be built.

Our evaluation (Section~\ref{subsec:refTests}) established correctness but not performance. A performance evaluation is therefore also left to future work, measuring the handshake's added latency and message-size overhead, the cost of the credential and key-binding operations, and how these scale with the number of agents and hops.

\section{Conclusion}
\label{sec:conclusions}
We began from a gap: the authentication mechanisms available for A2A were designed for static, pre-registered clients and do not fit autonomous agents that choose their counterparties at runtime and work on long-running tasks. From a use case in which the Agent Server raises its identity requirement in the middle of a task, we derived three requirements: step-up authentication (R1), requirements that persist as task state across asynchronous, long-running tasks (R2), and a rich set of identity and context claims (R3a, R3b). The OAuth 2.0 Client Credentials grant that A2A supports today, with any of its registration flows, meets none of them fully. Among the alternatives, HTTP Message Signatures is a published IETF standard that does not itself define agent identity, and x401 and AAuth are still drafts. None of them meets all three either: x401 lets a Verifier raise its credential requirement during an interaction, and AAuth its authorization requirement, but neither holds the requirement as the state of an A2A task or has the resulting proof consumed by that task.

We proposed an in-protocol Agent Client authentication mechanism for A2A in which the Agent Server issues its identity requirement inside the A2A messages, at the moment it arises, and verifies a holder-bound Verifiable Presentation bound to that task, with no runtime dependency on a third-party authorization server. It meets all three requirements. We then analyzed its security against an attacker that fully controls the agent's reasoning component. Because the proof is signed by a key the reasoning component never holds, and because the Agent Server processes the task only after the authentication exchange has completed, the in-protocol channel satisfies the two conditions that an off-protocol channel meets by design. We verified six security properties with ProVerif for an unbounded number of sessions, and showed by mutation that each verification step of the protocol is necessary. The analysis found one weakness: if a presentation leaks before the Agent Server consumes it, an attacker can take over the continuation of the task session, although it can neither impersonate the agent for another task nor alter the original request. Binding the presentation to the TLS channel removes this weakness; the specification draft defines it as an option, and the reference implementation tests it. A reference implementation, whose 425 automated tests all pass, demonstrates the mechanism over A2A.

This mechanism is deliberately one building block: it establishes which agent, acting for which Subject, is calling, and leaves delegation and authorization to layers built on top of it. Open points remain, in particular the semantics of comparing presented credentials with the claims required, and a performance evaluation (Sections~\ref{sec:studylimitations} and~\ref{sec:future}).

\bibliographystyle{plainnat}
\bibliography{references,references_additions}

\end{document}